\documentclass[aps,10pt,pra,twocolumn,nofootinbib,superscriptaddress]{revtex4-2}
\usepackage{bm,dcolumn,amsmath,graphicx,amsfonts,amssymb,physics}
\usepackage{mathtools}

\newcommand{\smallspace}{\rule{0pt}{2.5ex}}

\usepackage{hyperref,xcolor}
\definecolor{cite}{rgb}{0.,0.,0.9}
\hypersetup{colorlinks,linkcolor={cite},citecolor={cite},urlcolor={cite}}

\renewcommand{\v}[1]{\ensuremath{\boldsymbol{#1}}} 
\newcommand{\matel}[3]{\langle{#1}|{#2}|{#3}\rangle}
\newcommand{\redmatel}[3]{\langle{#1}\|{#2}\|{#3}\rangle}

\definecolor{greytext}{gray}{0.43}

\begin{document}

\title{Theoretical Study of Samarium for Atomic Parity Violation and New Physics Searches}

\date{\today}

\author{Benjamin M. Roberts}\email[]{b.roberts@uq.edu.au}
\affiliation{School of Mathematics and Physics, The University of Queensland, Brisbane QLD 4072, Australia}

\author{Vladimir A. Dzuba}
\affiliation{School of Physics, University of New South Wales, Sydney 2052, Australia}

\author{Cameron J. West}
\affiliation{School of Mathematics and Physics, The University of Queensland, Brisbane QLD 4072, Australia}

\author{Victor V. Flambaum}
\affiliation{School of Physics, University of New South Wales, Sydney 2052, Australia}

\begin{abstract}
\noindent
We present a theoretical study of atomic parity violation (APV) and related observables in samarium ($Z=62$).
Samarium is a promising candidate for APV measurements owing to the presence of nearly degenerate levels of opposite parity, which can strongly enhance APV amplitudes, as well as long-lived metastable states.
The weak-interaction mixing between these levels involves $p$ and $d$ electrons. Consequently, the contribution of an additional low-mass $Z'$ boson is relatively enhanced in matrix elements involving higher-angular-momentum orbitals ($p$--$d$, $d$--$f$).
Samarium has seven stable isotopes, five with zero nuclear spin, allowing isotope-ratio measurements of APV in which atomic-theory uncertainties cancel.
We perform relativistic many-body calculations of the atomic spectrum and parity-violating, electric dipole, electric quadrupole, and magnetic dipole transition amplitudes.
We consider both nuclear-spin-independent and nuclear-spin-dependent parity violation, the neutron skin effect, and the prospects for measuring APV through optical rotation and Stark interference.
We identify several strongly enhanced APV amplitudes, the largest of which is comparable to the largest measured to date in ytterbium, making Stark-interference measurements feasible.
We assess the sensitivity to new long-range parity-violating interactions and demonstrate that the same nearly degenerate level pairs also provide transitions with enhanced sensitivity to variations of the fine-structure constant.
\end{abstract}

\maketitle

\section{Introduction}

Measurements of atomic parity violation (APV) provide a sensitive low-energy probe of the electroweak sector of the Standard Model, and are complementary to high-energy collider searches for new physics~\cite{Ginges:2003qt, Roberts:2014bka, Safronova:2017xyt}.
The most precise APV measurement to date was carried out in cesium~\cite{Wood:1997zq}, and combined with high-precision atomic theory has enabled stringent tests of the electroweak interaction at low momentum transfer~\cite{Dzuba:2002kx, Porsev:2009pr, Dzuba:2012kx} (see also Refs.~\cite{Toh:2019iro, Sahoo:2021thl, Roberts:2021esp, TranTan:2023kll}).
Beyond the Standard Model, APV measurements are sensitive to new parity-violating interactions mediated by light bosons~\cite{Dzuba:2017puc, Dzuba:2022vrv, Flambaum:2026dhv, West:2608.26532}, making heavy, complex atoms with large nuclear charge particularly attractive targets.
The contribution of a low-mass $Z'$ boson is relatively enhanced in matrix elements between orbitals of higher angular momentum ($p$--$d$, $d$--$f$), which have negligible overlap with the nucleus and so contribute little to the Standard Model amplitude~\cite{Dzuba:2022vrv, Flambaum:2026dhv, Dzuba:2607.17440}.

Samarium ($Z=62$) has been recognized as a promising candidate for APV measurements since the 1980s, when a series of experiments searched for parity non-conserving optical rotation in this system~\cite{Gongora:1986.19.L291, Davies:1987.20.5371, Davies:1989.22.741, Wolfenden:1993.26.1379, Warrington:1995zz, Lucas:1998.58.3457}.
These studies were limited by the small size of the effect, and did not make use of the close levels of opposite parity.
Recently there has been renewed experimental focus, including a proposal to search for the nuclear anapole moment, and identification of new energy levels~\cite{Aramyan:2026eij}.
A key feature of Sm is the presence of pairs of nearly degenerate levels of opposite parity in its spectrum; such accidental near-degeneracies can strongly enhance the APV amplitude~\cite{Roberts:2014ora}, potentially allowing measurements at improved sensitivity.
The pairs identified in this work correspond to $p$--$d$ mixing (Table~\ref{tab:pairs}), and may have been overlooked in earlier studies because only $s$--$p$ mixing was considered.
The small energy intervals nonetheless lead to strong enhancement.
Sm also has seven stable isotopes, five of them with zero nuclear spin, which makes it well suited to measurements of ratios of APV amplitudes along the isotope chain, in which the uncertainty of the atomic calculations cancels~\cite{Dzuba:1986.1.243}.
Samarium also possesses long-lived metastable states, which offer opportunities for precision spectroscopy~\cite{Rochester:1999.59.3480, DenHartog:2013.46.185001, Aramyan:2026eij}.
The same near-degeneracies additionally make the low-frequency transitions between the paired levels highly sensitive to a possible variation of the fine-structure constant, as has been exploited in dysprosium~\cite{Dzuba:2003zz, Leefer:2013waa}.
With renewed experimental activity in this system, accurate theoretical predictions of the relevant atomic matrix elements are timely.
In this work we present a theoretical study of Sm, calculating APV amplitudes and other spectroscopic observables to motivate and interpret experiment.

\section{Method for Calculations}
\label{sec:method}

Samarium has a complex open-shell ground configuration ($4f^66s^2$) with eight valence electrons above a closed xenon-like core, making it a demanding system for many-body calculations.
The many-electron wavefunctions are constructed using the configuration interaction with perturbation theory (CIPT) method~\cite{Dzuba:2017.95.012503}.
For full details, see that paper; here we provide a brief overview of the method, detailing the specific choices made for this work.

The starting point is the standard configuration interaction (CI) method, in which the effective valence-space Hamiltonian is taken to be~\cite{Dzuba:1996.54.3948}
\begin{equation}
    H^{\rm CI} =
        \sum_i^M(h_D + V^{N-M}) 
        + \sum_{\{ij\}}^M\frac{1}{r_{ij}},
\end{equation}
where $h_D$ is the usual single-particle Dirac Hamiltonian (including the nuclear potential), $V^{N-M}$ is the frozen Hartree-Fock potential due to closed Xe-like core configuration, and the sum runs over $M=8$ valence electrons.

Then, the eight-electron valence-space wavefunctions are expanded over configuration-state basis functions,
\begin{equation}\label{eq:Psi}
  \Psi_n = \sum_I \, c_{I}^n \, \Phi_I .
\end{equation}
The configuration functions, $\Phi_I$, are $M$-electron states of definite $J$, $J_z$, and parity, and are constructed from Slater determinants of single-particle orbitals.
The single-electron orbitals are generated as Hartree-Fock eigenstates starting from a $V^{N-1}$ potential with a $[\text{Xe}]4f^66s^1$ core configuration, expanded in a B-spline basis~\cite{Dzuba:1998.57.2459, Johnson:1988zzd}.

The coefficients $c_{I}^n$ and energies $E_n$ in Eq.~\eqref{eq:Psi} are found by diagonalising the CI matrix:
\begin{equation}
  \sum_J \left(\langle I | H^\mathrm{CI} | J \rangle  - \delta_{IJ} E_n\right)c_{J}^n
    = 0.
\end{equation}
For systems with large number of valence electrons, the CI matrix grows extremely quickly, and the sum Eq.~\eqref{eq:Psi} must be strongly truncated for the problem to be tractable.
At the same time, such truncation often leads to unacceptable degradation in the accuracy.

To solve this problem, we employ the CIPT method~\cite{Dzuba:2017.95.012503}, in which the configuration basis states are divided into a low-energy group $P$ (of size $N_\mathrm{eff}$) that is diagonalised exactly, and a high-energy group $Q$.
The off-diagonal couplings within the high-energy $Q$ group are neglected, though the important diagonal effect is included perturbatively via modifying the $\langle I | H^\mathrm{CI} | J \rangle$ CI matrix elements~\cite{Dzuba:2017.95.012503}:
\begin{multline}
  \langle I | H^\mathrm{CI} | J \rangle \;\to\; \\
  \langle I | H^\mathrm{CI} | J \rangle
  + \sum_{K \in Q} \frac{\langle I | H^\mathrm{CI} | K \rangle \langle K | H^\mathrm{CI} | J \rangle}{E^{(0)} - E_K},
  \label{eq:cipt}
\end{multline}
where $I,J$ are members of the low-energy subspace $P$, $E_K = \langle K|H^\mathrm{CI}|K\rangle$, and $E^{(0)}$ is an approximation to the state energy, which is updated using an iterative procedure (see Ref.~\cite{Dzuba:2017.95.012503} for details).
This allows a large number of configurations $N_s \gg N_\mathrm{eff}$ to be accounted for without enlarging the diagonalisation, and generally leads to very good accuracy with acceptably small computational cost~\cite{Lackenby:2018jbj}.

Core excitations from the closed-shell core are not included directly in the wavefunction calculation.
The dominant core-excitation contributions to transition matrix elements are, however, accounted for via the time-dependent Hartree-Fock (TDHF) method~\cite{Dzuba:1984.17.1953}, which is equivalent to the random-phase approximation (RPA).
In principle, the calculations could be further improved by accounting for core-valence correlations via standard many-body perturbation theory, or by including an effective semi-empirical core-polarization operator, which for large $r$ behaves as
$V_{\rm cp} \sim 1/r^4$.
Since the leading source of uncertainty in this work stems from the approximate treatment of the valence CI problem, we do not further consider these effects here.

\begin{table}
\begin{ruledtabular}
\caption{Nonrelativistic configurations which are included into the main CI matrix [states $I$ and $J$ in Eq.~\eqref{eq:cipt}].
In Method I, only the leading configurations ($4f^6 6s^1 5d^1$, $4f^6 6s^2$, or $4f^6 6s^1 6p^1$) are included.
}
\label{tab:configs}
    \begin{tabular}{llll}
    Method:     & II                 & III                & IV                 \\
    \hline
    Even & $4f^6 6s^1 5d^1$ & $4f^6 6s^1 5d^1$ & $4f^6 6s^1 5d^1$ \\
         & $4f^6 6s^2$      & $4f^6 6s^2$       & $4f^6 6s^2$       \\
         &                    & $4f^6 6s^1 7s^1$ & $4f^6 6s^1 7s^1$ \\
         &                    & $4f^6 6p^2$       & $4f^6 6p^2$       \\
         &                    &                    & $4f^6 5d^2$       \\
         &                    &                    & $4f^6 6s^1 6d^1$ \\
         &                    &                    & $4f^5 6s^1 6p^1 6d^1$\tablenotemark[1] \\
    \hline
    \smallspace
    Odd  & $4f^6 6s^1 6p^1$ & $4f^6 6s^1 6p^1$ & $4f^6 6s^1 6p^1$ \\
         & $4f^6 5d^1 6p^1$ & $4f^6 5d^1 6p^1$ & $4f^6 5d^1 6p^1$ \\
         &                    & $4f^6 7s^1 6p^1$ & $4f^6 7s^1 6p^1$ \\
         &                    & $4f^6 6d^1 6p^1$ & $4f^6 6d^1 6p^1$ \\
         &                    &                    & $4f^6 6s^1 7p^1$
    \end{tabular}
\end{ruledtabular}
\tablenotetext[1]{Included for $J=0,1$ only}
\end{table}

To assess the sensitivity of results to the truncation of the CI space, we employ four approximation methods of increasing complexity, labeled Methods I--IV in Table~\ref{tab:configs}.
Method I includes only the single dominant configuration for each set of levels into the main CI matrix (states $I,J$ in Eq.~\eqref{eq:cipt}).
Despite the very small matrix size, this method already yields very good accuracy for the relative energies as well as the $E1$ matrix elements at very low computational cost.
At the same time, the explicit configuration mixing is important for parity-non-conserving (PNC) matrix elements, as discussed further below.
Methods II--IV progressively expand the CI matrix to include additional non-leading configurations, and are used to assess the stability of transition matrix elements.
The enlarged CI matrix increases the computational cost, but this remains modest.
For the perturbation corrections (states $K$ in Eq.~\eqref{eq:cipt}), we include single excitations from the set of leading configurations up to $14spdf$, and double excitations up to $8spdf$, for all cases.
The full spectrum is calculated only using Method I.
Due to the larger computational cost, the other methods are used only to calculate the specific states of interest for the relevant transitions matrix elements.

Samarium calculations have been performed previously using the CI method in Ref.~\cite{Porsev:1997.56.3535}, and the system has recently been considered for nuclear-spin-dependent parity violation via the anapole moment~\cite{Aramyan:2026eij}.
A related system, dysprosium, shares the feature of nearly degenerate opposite-parity levels and has been studied using a different theoretical approach~\cite{Dzuba:2010.81.052515}; experimental searches for APV in dysprosium have also been carried out~\cite{Nguyen:1997zz}.

\section{Spectrum}
\label{sec:spectrum}

\begin{figure}
\centering
\includegraphics[width=0.95\linewidth]{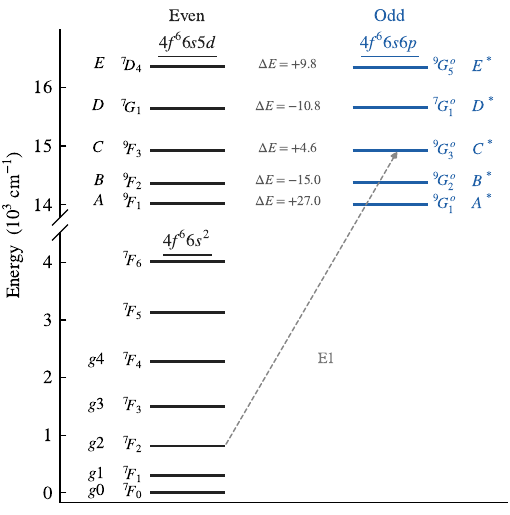}
\caption{Low-lying levels of Sm: the $4f^66s^2\,^7\!F_J$ ground multiplet, and the near-degenerate even (black) and odd (blue) pairs of Table~\ref{tab:pairs}, with splittings $\Delta E$ in cm$^{-1}$.
The dashed arrow marks the $g2\to C^*$ $E1$ transition.}
\label{fig:levels}
\end{figure}

Samarium has three low-lying valence configurations relevant to this work: the ground configuration $4f^66s^2$ (even parity), and the excited configurations $4f^66s5d$ (even) and $4f^66s6p$ (odd).
A key feature of the Sm spectrum is the existence of several pairs of opposite-parity levels with total angular momentum $\Delta J=0,1$ and very small energy splittings $\Delta E$, which are the states of primary interest for enhanced APV effects.
These pairs are identified and labeled $A$--$E$ (even) and $A^*$--$E^*$ (odd) in Table~\ref{tab:pairs}.
The relevant level diagram is shown in Fig.~\ref{fig:levels}.
Our calculated energy levels, Land\'{e} $g$-factors, and fine-structure intervals are compared with experimental data~\cite{NIST} in Tables~\ref{tab:E-even-ss}--\ref{tab:E-odd}.
These calculations are all performed with the smallest CI space, `Method I'.

\begin{table}
\begin{ruledtabular}
\caption{Pairs of close opposite-parity levels for levels with  $\Delta J=0,1$, showing the level positions $E$ and energy splitting $\Delta E$ (cm$^{-1}$)~\cite{NIST}. The levels are labeled for ease of reference.}
\label{tab:pairs}
\begin{tabular}{lc D{.}{.}{5.2} lc D{.}{.}{5.2} D{.}{.}{3.2} c}
    \multicolumn{1}{c}{}  & \multicolumn{2}{c}{Even ($4f^66s5d$)} && \multicolumn{2}{c}{Odd ($4f^66s6p$)} &  \\
    \cline{1-3}\cline{4-6}
       & \multicolumn{1}{c}{Conf.} & \multicolumn{1}{c}{$E$} && \multicolumn{1}{c}{Conf.} & \multicolumn{1}{c}{$E$} & \multicolumn{1}{c}{$\Delta E$} & \multicolumn{1}{c}{$\Delta J$}\\
    \hline
    $A$  & $^9\!F_1$ & 14026.45 &$A^*$  & $^9\!G^o_1$ & 13999.50 & 26.95 &0\\
    $B$  & $^9\!F_2$ & 14365.50 &$B^*$ & $^9\!G^o_2$ & 14380.50 & -15.00 &0\\
    $C$  & $^9\!F_3$ & 14920.45 &$C^*$ & $^9\!G^o_3$ & 14915.83 & 4.62 &0\\
    $D$  & $^7\!G_1$ & 15639.80 &$D^*$ & $^7\!G^o_1$ & 15650.55 & -10.75 &0\\
    \smallspace
    $E$  & $^7\!D_4$ & 16354.60 &$E^*$ & $^9\!G^o_5$ & 16344.77 & 9.83 &1\\
\end{tabular}
\end{ruledtabular}
\end{table}

The calculated spectrum shows reasonable overall agreement with experiment.
For the ground configuration $4f^66s^2$ (Table~\ref{tab:E-even-ss}), the $g$-factors are reproduced with high accuracy across the entire $^7\!F$ multiplet, and the fine-structure intervals are in good agreement with experiment.
The absolute energies of the excited $4f^66s5d$ and $4f^66s6p$ configurations are systematically shifted upward relative to experiment, largely due to the neglect of core-valence correlations.
For these configurations, theory energies in Tables~\ref{tab:E-even-sd} and~\ref{tab:E-odd} are shifted so that the lowest level of each configuration agrees with experiment, i.e., the tables show the calculated relative positions of levels within each group.
This constant shift is consistent with the excluded core-valence correlations, which scale as $\delta V\sim \alpha_c/r^4$, where $\alpha_c$ is the effective core polarisability, and are therefore approximately constant for a given configuration.

\begin{table}[]
\begin{ruledtabular}
\caption{Experimental and theoretical energy levels (cm$^{-1}$), Land\'{e} $g$-factors, and 
fine-structure intervals $\Delta E_{\rm fs}$ (cm$^{-1}$) for 
even-parity levels of Sm with leading configuration 
$4f^6 6s^2$. The states of interest are labeled $g0$\,--\,$g4$ for ease of reference.}
\label{tab:E-even-ss}
\begin{tabular}{rrl rlr rlr}
    \multicolumn{3}{c}{$4f^6 6s^2$} &\multicolumn{3}{c}{Expt.~\cite{NIST}} & \multicolumn{3}{c}{CIPT (this work)} \\
    \cline{2-3} \cline{4-6} \cline{7-9}
    \multicolumn{2}{c}{State}&J & \multicolumn{1}{c}{$E$} & \multicolumn{1}{c}{$g$} & \multicolumn{1}{c}{$\Delta E_{\rm fs}$} & \multicolumn{1}{c}{$E$} & \multicolumn{1}{c}{$g$} & \multicolumn{1}{c}{$\Delta E_{\rm fs}$}\\
    \hline
    $g0$&$^7\!F$ & 0 & 0     & 0 &      & 0     &  0    &      \\
    $g1$&   & 1 & 293   & 1.498 & 293  & 261   & 1.499 &      \\
    $g2$&   & 2 & 812   & 1.498 & 519  & 744   & 1.499 & 483  \\
    $g3$&   & 3 & 1490  & 1.497 & 678  & 1395  & 1.498 & 651  \\
    $g4$&   & 4 & 2273  & 1.496 & 784  & 2377  & 1.498 & 982  \\
    &   & 5 & 3125  & 1.495 & 852  & 3584  & 1.497 & 1208 \\
    &   & 6 & 4021  & 1.494 & 895  & 4582  & 1.496 & 998  \\
    &   &   &       &       &      &       &       &      \\
    &$^5\!D$ & 0 & \tablenotemark[1]14565 &       &      & 16837 &    &         \\
    &   & 1 & 15915 &       & 1350 & 19021 & 1.497 & 2184 \\
    &   & 2 & 17864 &       & 1950 & 21329 & 1.495 & 2309 \\
    &   & 3 & 20196 &       & 2331 & 23850 & 1.493 & 2521 \\
    &   & 4 & ---  &       &      & 26581 & 1.483 & 2731
\end{tabular}
\tablenotetext[1]{Recently identified in Ref.~\cite{Aramyan:2026eij}.}
\end{ruledtabular}
\end{table}

\begin{table*}[]
\begin{ruledtabular}
\caption{Comparison of experimental and theoretical energy levels (cm$^{-1}$), Land\'{e} $g$-factors, and 
fine-structure intervals $\Delta E_{\rm fs}$ (cm$^{-1}$) for 
even-parity levels of Sm with leading configuration 
$4f^6 6s\,5d$. Theory energies are shifted so that the lowest 
level of each configuration agrees with experiment. The states of particular interest are labelled $A$--$E$ in the first column.}
\label{tab:E-even-sd}
\begin{tabular}{l rl D{.}{.}{5.0}D{.}{.}{2.3}D{.}{.}{5.0} D{.}{.}{5.0}D{.}{.}{2.3}D{.}{.}{5.0}}
    &\multicolumn{2}{c}{$4f^6\,6s^1\,5d^1$} &\multicolumn{3}{c}{Expt.~\cite{NIST}} & \multicolumn{3}{c}{CIPT (this work)} \\
    \cline{2-3}\cline{4-6} \cline{7-9}
    &\multicolumn{1}{r}{State} & \multicolumn{1}{l}{$J$} & \multicolumn{1}{c}{$E$} & \multicolumn{1}{c}{$g$} & \multicolumn{1}{c}{$\Delta E_{\rm fs}$} & \multicolumn{1}{c}{$E$} & \multicolumn{1}{c}{$g$} & \multicolumn{1}{c}{$\Delta E_{\rm fs}$}\\
    \hline
    \smallspace
    & $^9\!H$  & 1 & 10801 & -0.980 &     & 10801 & -0.974 &  \\
    &     & 2 & 11045 & 0.670  & 244 & 11039 & 0.677  & 238   \\
    &      & 3 & 11407 & 1.080  & 362 & 11373 & 1.090  & 334   \\
    &     & 4 & 11878 & 1.250  & 471 & 11803 & 1.255  & 430   \\
    &     & 5 & 12445 & 1.330  & 568 & 12327 & 1.336  & 524   \\
    &     & 6 & 13096 & 1.385  & 650 & 12947 & 1.382  & 620   \\
    &     & 7 & 13815 & 1.410  & 719 & 13635 & 1.411  & 688   \\
    &     & 8 & 14592 & 1.430  & 777 & 14388 & 1.429  & 753   \\
    &     & 9 & 15419 & 1.445  & 827 & 15217 & 1.442  & 829   \\
    \smallspace
    & $^9\!D$  & 2 & 12313 & 2.560  &     & 12405 & 2.594  &       \\
    &      & 3 & 12847 & 2.050  & 534 & 12706 & 2.044  & 301   \\
    &     & 4 & 13458 & 1.830  & 612 & 13231 & 1.816  & 525   \\
    &     & 5 & 14203 & 1.715  & 744 & 13980 & 1.701  & 749   \\
    &     & 6 & 15083 & 1.660  & 880 & 14973 & 1.635  & 993   \\
    \smallspace
    & $^7\!H$  & 2 & 13050 & 0.020  &     & 14204 & 0.036  &       \\
    &      & 3 & 13543 & 0.770  & 493 & 14666 & 0.781  & 462   \\
    &     & 4 & 14154 & 1.075  & 612 & 15225 & 1.077  & 559   \\
    &     & 5 & 14856 & 1.240  & 702 & 15891 & 1.225  & 665   \\
    &     & 6 & 15617 & 1.360  & 761 & 16651 & 1.316  & 760   \\
    &     & 7 & 16393 & 1.430  & 775 & 17357 & 1.462  & 705   \\
    &     & 8 & 17271 & 1.435  & 878 & 18427 & 1.385  & 1070  \\
    \smallspace
    & --- & 1 & 13369 & 2.650  &     & 13633 & 2.714  & \\
    \smallspace
    & $^9\!G$  & 0 & 13551 & 0  &     & 13828 & 0  &       \\
    &     & 1 & 13733 & 2.010  & 181 & 14165 & 2.207  & 337   \\
    &     & 2 & 13688 & 1.780  & -45 & 13829 & 1.841  & -336  \\
    &     & 3 & 14057 & 1.630  & 369 & 14156 & 1.662  & 327   \\
    &     & 4 & 14564 & 1.575  & 507 & 14615 & 1.589  & 459   \\
    &     & 5 & -     &       &     & 15196 & 1.556  & 581   \\
    &     & 6 & -     &       &     & 15867 & 1.542  & 672   \\
    &     & 7 & -     &       &     & 16461 & 1.520  & 593   \\
    &     & 8 & -     &       &     & 17540 & 1.484  & 1079  \\
    \smallspace
    $A$ & $^9\!F$  & 1 & 14026 & 2.920  &     & 14984 & 2.646  &       \\
    $B$ &     & 2 & 14366 & 1.845  & 339 & 14638 & 1.819  & -346  \\
    $C$ &     & 3 & 14920 & 1.740  & 555 & 15153 & 1.724  & 515   \\
    &     & 4 & -     &       &     & 15766 & 1.616  & 613   \\
    &     & 5 & -     &       &     & 16393 & 1.576  & 627   \\
    &     & 6 & -     &       &     & 17007 & 1.543  & 614   \\
    &     & 7 & -     &       &     & 17590 & 1.420  & 583   \\
    \smallspace
    & $^7\!P$  & 2 & 14551 & 2.340  &     & 15116 & 2.301  &       \\
    \smallspace
    & $^9\!P$  & 3 & 14612 & 2.140  &     & 15461 & 2.126  &       \\
       &   & 4 & -     &       &     & 16642 & 1.891  & 1181  \\
    &     & 5 & -     &       &     & 17914 & 1.751  & 1271  \\
    \smallspace
    & $^7\!D$  & 1 & -     &       &     & 16634 & 2.560  &       \\
       &   & 2 & 14784 & 1.930  &     & 15925 & 1.893  & -709  \\
    &     & 3 & 15525 & 1.840  & 741 & 16149 & 1.873  & 224   \\
    $E$ &     & 4 & 16355 & 1.640  & 830 & 17136 & 1.659  & 987   \\
    &     & 5 & -     &       &     & 18207 & 1.576  & 1071  \\
    \smallspace
    $D$ & $^7\!G$  & 1 & 15640 & 0.180  &     & 17451 & 0.569  &       \\
    &     & 2 & 15955 & 1.085  & 315 & 17155 & 1.324  & -296  \\
    &     & 3 & -     &       &     & 17697 & 1.342  & 542   \\
    &     & 4 & -     &       &     & 18015 & 1.539  & 319   \\
    &     & 5 & -     &       &     & 18929 & 1.436  & 914   \\
    &     & 6 & -     &       &     & 19498 & 1.430  & 569   \\
    &     & 7 & -     &       &     & 20613 & 1.402  & 1116  \\
    \smallspace
    & $^7\!F$  & 0 & 15794 & 0  &     & 16879 &  0      &       \\
    \smallspace
    & --- & 3 & 15835 & 1.815  &     & 16905 & 1.718  &       \\
    \smallspace
    & $^7\!H$  & 2 & 18176 & 0.020  &     & 19446 & 0.032  &              
\end{tabular}
\end{ruledtabular}
\end{table*}

\begin{table*}[]
\begin{ruledtabular}
\caption{Comparison of experimental and theoretical energy levels (cm$^{-1}$), Land\'{e} $g$-factors, and 
fine-structure intervals $\Delta E_{\rm fs}$ (cm$^{-1}$) for 
odd-parity levels of Sm with leading configuration 
$4f^6 6s\,6p$. Theory energies are shifted so that the lowest 
level aligns with experiment. The states of particular interest are labelled $A^*$--$E^*$ in the first column.}
\label{tab:E-odd}
\begin{tabular}{l rl D{.}{.}{5.0}D{.}{.}{2.3}D{.}{.}{5.0} D{.}{.}{5.0}D{.}{.}{2.3}D{.}{.}{5.0}}
    &\multicolumn{2}{c}{$4f^{6}\,6s^1\,6p^1$} &\multicolumn{3}{c}{Expt.~\cite{NIST}} & \multicolumn{3}{c}{CIPT (this work)} \\
    \cline{2-3}\cline{4-6} \cline{7-9}
    &\multicolumn{1}{r}{State} & \multicolumn{1}{l}{$J$} & \multicolumn{1}{c}{$E$} & \multicolumn{1}{c}{$g$} & \multicolumn{1}{c}{$\Delta E_{\rm fs}$} & \multicolumn{1}{c}{$E$} & \multicolumn{1}{c}{$g$} & \multicolumn{1}{c}{$\Delta E_{\rm fs}$}\\
    \hline
    \smallspace
     	&	 $^9\!G^o$ 	&	0	&	13796	&	 0 	&	 	&	13796	&	 0 	&	 \\
    $A^*$ 	&	  	&	1	&	14000	&	1.5	&	203	&	14002	&	1.502	&	205 \\
    $B^*$ 	&	  	&	2	&	14381	&	1.5	&	381	&	14381	&	1.502	&	380 \\
    $C^*$ 	&	  	&	3	&	14916	&	1.49	&	535	&	14911	&	1.502	&	530 \\
     	&	  	&	4	&	15579	&	1.5	&	663	&	15582	&	1.501	&	671 \\
    $E^*$ 	&	  	&	5	&	16345	&	1.505	&	766	&	16372	&	1.499	&	789 \\
     	&	  	&	6	&	17194	&	1.5	&	849	&	17262	&	1.498	&	890 \\
     	&	  	&	7	&	18119	&	1.49	&	925	&	18218	&	1.497	&	956 \\
     	&	  	&	8	&	19139	&	1.5	&	1020	&	19269	&	1.497	&	1052 \\
    \smallspace
     	&	 $^9\!F^o$ 	&	1	&	14864	&	3.1	&	  	&	14990	&	3.236	&	 \\
     	&	  	&	2	&	15040	&	2.365	&	176	&	15039	&	2.527	&	49 \\
     	&	 $^9\!F^o$ 	&	3	&	16211	&	1.76	&	1172	&	16155	&	1.786	&	1116 \\
     	&	  	&	4	&	16891	&	1.605	&	679	&	16863	&	1.645	&	708 \\
     	&	  	&	5	&	17587	&	1.545	&	697	&	17629	&	1.582	&	766 \\
     	&	  	&	6	&	18298	&	1.52	&	711	&	18445	&	1.551	&	816 \\
     	&	  	&	7	&	19006	&	1.51	&	707	&	19241	&	1.528	&	796 \\
    \smallspace
     	&	 $^9\!D^o$ 	&	2	&	15567	&	2.235	&	  	&	15532	&	2.146	&	 \\
     	&	  	&	3	&	15507	&	1.965	&	-60	&	15507	&	2.014	&	-25 \\
     	&	  	&	4	&	16132	&	1.79	&	624	&	16165	&	1.811	&	658 \\
     	&	  	&	5	&	16859	&	1.705	&	728	&	16973	&	1.709	&	808 \\
     	&	  	&	6	&	17655	&	1.65	&	795	&	17903	&	1.651	&	930 \\
    \smallspace
     	&	 $^5\!D^o$ 	&	0	&	15586	&	0	&	  	&	16076	&	0	&	 \\
    \smallspace
    $D^*$ 	&	 $^7\!G^o$ 	&	1	&	15651	&	-0.13	&	  	&	15934	&	-0.271	&	 \\
     	&	  	&	2	&	16116	&	0.96	&	466	&	16366	&	0.913	&	433 \\
     	&	  	&	3	&	16748	&	1.27	&	632	&	16958	&	1.225	&	592 \\
     	&	  	&	4	&	17505	&	1.395	&	756	&	17696	&	1.359	&	738 \\
     	&	  	&	5	&	18350	&	1.44	&	846	&	18558	&	1.420	&	862 \\
     	&	  	&	6	&	19254	&	1.47	&	904	&	19511	&	1.449	&	953 \\
     	&	  	&	7	&	20212	&	1.475	&	958	&	20505	&	1.466	&	994 \\
    \smallspace
     	&	 $^5\!D^o$ 	&	1	&	16112	&	1.5	&	  	&	16485	&	2.135	&	 \\
    \smallspace
     	&	  	&	2	&	16682	&	1.77	&	  	&	16901	&	1.891	&	 \\
    \smallspace
     	&	 $^7\!D^o$ 	&	1	&	16691	&	2.83	&	  	&	16782	&	2.238	&	 \\
     	&	  	&	2	&	 - 	&	 	&	  	&	17798	&	0.595	&	1016 \\
     	&	  	&	3	&	 - 	&	 	&	  	&	18525	&	1.301	&	727 \\
     	&	  	&	4	&	 - 	&	 	&	  	&	18296	&	1.545	&	-229 \\
     	&	  	&	5	&	19265	&	1.458	&		&	19290	&	1.477	&	994 \\ 
    \smallspace
     	&	  	&	0	&	17811	&	0	&	  	&	17988	&	0	&	 \\
     	&	  	&	1	&	 - 	&	 	&	  	&	18104	&	1.292	&	116 \\
     	&	  	&	2	&	17190	&	1.425	&	  	&	17483	&	1.460	&	-621 \\
     	&	 $^7\!F^o$ 	&	3	&	17831	&	1.215	&	641	&	18243	&	1.271	&	760 \\
     	&	  	&	4	&	19192	&	1.27	&	1361	&	18999	&	1.370	&	756 \\
     	&	  	&	5	&	20153	&	1.44	&	962	&	19870	&	1.465	&	870 \\
     	&	  	&	6	&	21056	&	1.455	&	902	&	20400	&	1.401	&	530 \\
    \smallspace
     	&	  	&	3	&	17244	&	1.62	&	  	&	17483	&	1.657	&	 \\
\end{tabular}
\end{ruledtabular}
\vspace{2cm}
\end{table*}

The near-degenerate opposite-parity pairs $A$--$D$ are identified by matching theoretical assignments with experimental levels from NIST database~\cite{NIST}; the resulting pairs and their energy splittings $\Delta E$ are given in Table~\ref{tab:pairs}.
The splittings are very small (ranging from approximately 5 to 30\,cm$^{-1}$), directly setting the scale of the potential APV enhancement.
The calculation for the even $D$ state carries somewhat larger uncertainty: the theoretical $g$-factor for the $^7\!G_1$ even level ($g = 0.569$) differs notably from the experimental value ($g = 0.180$), though no other nearby $J=1$ levels with a comparably anomalous $g$-factor is found in either the experimental or theoretical spectrum.
This possibly implies the presence of strong configuration mixing, and therefore potentially lower theoretical accuracy for matrix elements involving this state.

The theoretical assignments also provide classification for levels that carry no term symbol in the NIST database: for example, the level observed at 15040\,cm$^{-1}$ is identified as $^9\!F^o_2$ of the $4f^66s^16p^1$ configuration.

\section{Transition Amplitudes and \\ Parity Violation}
\label{sec:amplitudes}

The APV amplitude for a transition $g\to X$ between states  of the same (nominal) parity is given by the sum-over-states expression
\begin{align}
  E_{{\rm PV},z} 
  & \approx \frac{\langle X | H_W | X^* \rangle \langle X^* | {D}_z | g \rangle}{E_X - E_{X^*}} + \text{tail},
  \label{eq:Epv}
\end{align}
where ${D}_z$ is the electric dipole operator ($z$-component), $H_W$ is the parity-violating Hamiltonian (discussed below), and $X$ is one of the even levels ($A$--$E$) with a close-lying odd partner $X^*$.
Here ``tail'' denotes the sum over all other intermediate states that are not nearly degenerate with $X$ (or $g$), which relatively are suppressed by their larger energy denominators:
\[
    \text{tail} = \sum_{n} \frac{\langle X | {D}_z | n \rangle \langle n | H_W | g \rangle}{E_g - E_n}
    + \sum_{n\neq X^*} \frac{\langle X | H_W | n \rangle \langle n | {D}_z | g \rangle}{E_X - E_n}.
\]
In Sm, terms in Eq.~\eqref{eq:Epv} involving nearly degenerate intermediate states $|X^*\rangle$ are strongly enhanced when $E_{X} \approx E_{X^*}$~\cite{Roberts:2014ora}.
In such cases, the single dominant term is expected to overwhelm the tail contribution, so we do not calculate the tail contribution here.
We also define the {\em reduced} PNC amplitude, $E_{\rm PV}$, 
\begin{equation}\label{eq:Epv-red}
    E_{{\rm PV},z} = (-1)^{J_X-m}
    \begin{pmatrix} J_X & 1 & J_g \\ -m & 0 & m \end{pmatrix}
    E_{\rm PV},
\end{equation}
where $(:::)$ is a 3$j$ symbol, which does not depend on the magnetic quantum numbers.

We consider two cases.
First, the nuclear-spin-independent (NSI) weak interaction Hamiltonian~\cite{Roberts:2014bka}
\begin{equation}
    H^Q_W = \frac{G_F}{2\sqrt{2}}\,Q_W\,\rho_N(r)\,\gamma^5,
\end{equation}
where $G_F$ is the Fermi constant, $\rho_N(r)$ is the nuclear density, 
\[
  4\pi\int_0^\infty \rho_N(r)\,r^2\,dr = 1 ,
\]
and $Q_W\!\sim\!-N$ is the nuclear weak charge.
This is a scalar operator, which can only connect states with $\Delta J=0$.

We also consider the nuclear spin dependent (NSD) weak interaction, which was considered recently for different transitions in Sm~\cite{Aramyan:2026eij}
\begin{equation}
  {H}^{\kappa}_W
  = \frac{G_F}{\sqrt{2}}\,\kappa\,\frac{\v{\alpha}\cdot\v{I}}{I}\,\rho_N(r),
  \label{eq:Hk}
\end{equation}
which can mix states with $\Delta J=0,\pm1$.
Here $\v{I}$ is the nuclear spin ($I=7/2$ for $^{147}$Sm and $^{149}$Sm), $\v\alpha=\gamma^0\v\gamma$ is the Dirac matrix, and $\kappa$ is the dimensionless nuclear-spin-dependent coupling, dominated in heavy atoms by the nuclear anapole moment~\cite{anapole1980JETP,anapole1984}.
For ease of comparison, we note another common convention (e.g., Ref.~\cite{Dzuba:2017puc}) writes the operator with
\[
    \frac{K}{I(I+1)}\,\varkappa\,\v{\alpha}\cdot\v{I},
\]
in place of $\kappa\,\v{\alpha}\!\cdot\!\v{I}/I$, where $l$ is the orbital angular momentum of the unpaired nucleon and $K=(I+1/2)(-1)^{I+1/2-l}$.
The two constants are related by
\[
    \kappa = \frac{K}{I+1}\,\varkappa .
\]
$H^{\kappa}_W$ is a scalar in the electron--nuclear space, and it mixes only hyperfine states $|(JI)F\rangle$ of the same $F$:
\begin{multline}
  \matel{(J_1 I)F}{H^{\kappa}_W}{(J_2 I)F}
  = \frac{1}{I}\,(-1)^{J_2+I+F}
  \begin{Bmatrix} J_1 & I & F \\ I & J_2 & 1 \end{Bmatrix}\\
    \times \sqrt{I(I+1)(2I+1)} \,
  \redmatel{\Psi_1 J_1}{H^{\kappa}_W}{\Psi_2 J_2},
  \label{eq:HkF}
\end{multline}
where $\{:::\}$ is a 6$j$ symbol, and the reduced matrix element of the electronic (rank-1) part is defined
\begin{equation}
  \redmatel{\Psi_1 J_1}{H^{\kappa}_W}{\Psi_2 J_2}
  \equiv \frac{G_F}{\sqrt2}\,\kappa\,\redmatel{\Psi_1 J_1}{\v{\alpha}\,\rho_N}{\Psi_2 J_2} .
  \label{eq:Hk-red}
\end{equation}
It is the quantity that we present in the tables.

To leading order, the relevant parity-mixing matrix elements are between states with leading configurations $4f^66s^15d^1 \to 4f^66s^16p^1$.
Therefore, the matrix element is proportional to the single-particle matrix element
$\matel{d_{3/2}}{h_W}{p_{3/2}}$, which is suppressed since the nuclear-spin-independent weak interaction is a contact operator and the high orbital angular momentum states have negligible nuclear overlap.
Even small admixture of, e.g., $4f^66s^2$ configurations into the even levels, and/or 
$4f^65d^16p^1$ into the odd levels, allows $\matel{6s}{h_W}{6p_{1/2}}$ to contribute, leading to a significant (relative) enhancement.
The RPA (core-polarisation) corrections additionally open similar $s$-$p$ channels through core excitations.
This configuration mixing enhances the amplitude, but also increases sensitivity to sub-dominant components of the wavefunction, which can reduce the accuracy.
The potential reduction in the accuracy may arise because the smaller sub-dominant $c_I$ coefficients~\eqref{eq:Psi} can be sensitive to normalisation constraint due to presence of terms that do not directly contribute to matrix element~\cite{Dzuba:2010.81.052515}.

\begin{table}
\begin{ruledtabular}
\caption{Reduced E1 matrix elements (absolute values, units $|e|a_0$) between states of interest.}
\label{tab:E1}
\begin{tabular}{llll D{.}{.}{1.3}D{.}{.}{1.3}D{.}{.}{1.3}D{.}{.}{1.3}D{.}{.}{1.3}}
    \multicolumn{4}{c}{Transition} 
        & \multicolumn{4}{c}{CIPT + RPA} 
        & \multicolumn{1}{c}{Ref.~\cite{Porsev:1997.56.3535}}\\
\cline{1-4}\cline{5-8}
    \multicolumn{2}{c}{$4f^66s^2$} &  \multicolumn{2}{c}{$4f^66s6p$}  
        & \multicolumn{1}{c}{I} 
        & \multicolumn{1}{c}{II} 
        & \multicolumn{1}{c}{III}
        & \multicolumn{1}{c}{IV}
        & \multicolumn{1}{c}{}\\
    \hline
    $g0$ & $^7\!F_0$ & $A^*$ & $^9\!G^o_1$ & 0.226 & 0.274 & 0.230 &  0.247 & 0.221 \\
    $g0$ & $^7\!F_0$ & $D^*$ & $^7\!G^o_1$ & 0.076  & 0.015 & 0.076 & 0.076  &       \\
    $g1$ & $^7\!F_1$ & $A^*$ & $^9\!G^o_1$ & 0.025  & 0.024  & 0.030  & 0.032 & 0.027 \\
    $g1$ & $^7\!F_1$ & $D^*$ & $^7\!G^o_1$ & 0.050 & 0.173 & 0.069  & 0.085 &       \\
    $g1$ & $^7\!F_1$ & $B^*$ & $^9\!G^o_2$ & 0.346 & 0.432  & 0.356  & 0.383 & 0.345 \\
    $g2$ & $^7\!F_2$ & $A^*$ & $^9\!G^o_1$ & 0.150  & 0.174 & 0.151  & 0.163 & 0.146 \\
    $g2$ & $^7\!F_2$ & $D^*$ & $^7\!G^o_1$ & 0.014  & 0.019  & 0.013 & 0.010  &       \\
    $g2$ & $^7\!F_2$ & $B^*$ & $^9\!G^o_2$ & 0.049  & 0.048  & 0.058 & 0.063  & 0.055 \\
    $g2$ & $^7\!F_2$ & $C^*$ & $^9\!G^o_3$ & 0.441  & 0.552 & 0.449  & 0.483 & 0.432 \\
    $g3$ & $^7\!F_3$ & $B^*$ & $^9\!G^o_2$ & 0.127  & 0.142 & 0.122 & 0.133  & 0.117 \\
    $g3$ & $^7\!F_3$ & $C^*$ & $^9\!G^o_3$ & 0.072 & 0.065 & 0.078 & 0.085  & 0.068 \\
    $g4$ & $^7\!F_4$ & $C^*$ & $^9\!G^o_3$ & 0.089 & 0.100 & 0.086  &   0.094  & 0.083 \\
    \multicolumn{2}{c}{\smallspace$4f^66s5d$} &  \multicolumn{2}{c}{$4f^66s6p$} &&&&& \\
\cline{1-2}\cline{3-4}
\smallspace
    $A$&$^9\!F_1$ & $A^*$& $^9\!G^o_1$ &	0.026 &	0.023 &	0.044 &	0.028 & \\
    $B$&$^9\!F_2$ & $B^*$& $^9\!G^o_2$ &	0.033 &	0.070 &	0.121 &	0.153 & \\
    $C$&$^9\!F_3$ & $C^*$& $^9\!G^o_3$ &	0.128 &	0.220 &	0.262 &	0.306 & \\
    $D$&$^7\!G_1$ & $D^*$& $^7\!G^o_1$ &	0.582 &	1.687 &	1.476 &	1.347 & \\
\smallspace
    $E$&$^7\!D_4$ & $E^*$& $^9\!G^o_5$ &	0.075 &	0.050 &	0.005 &	0.118\tablenotemark[1] & \\
\end{tabular}
\end{ruledtabular}
\tablenotetext[1]{Sensitive to the mixing of $^7\!D_4$ with nearby levels, see text.}
\end{table}

The relevant electric dipole $E1$, and parity-violation $H^Q_W$ and $H^\kappa_W$ matrix elements are presented in Tables~\ref{tab:E1}, \ref{tab:PNC}, and~\ref{tab:anapole}, respectively.
Except for a few cases where the matrix element is very small, the electric dipole matrix elements are fairly insensitive to the direct inclusion of CI admixtures.
The biggest exception is the $E$-$E^*$ transition, which is nonrelativistically forbidden, and thus cannot be determined with high accuracy.

The NSI $H^Q_W$ parity-violation matrix elements (Table~\ref{tab:PNC}), on the other hand, are very sensitive for the reasons outlined above.
Once the explicit configuration mixing is accounted for, the PNC matrix elements are acceptably stable, with very good agreement between methods III and IV, indicating reasonably high accuracy, particularly for the larger `$B$' and `$C$' matrix elements.

The matrix elements of the NSD parity-violation operator $H^{\kappa}_W$ (Table~\ref{tab:anapole}) arise through the same $s$--$p$ mixing as for the NSI case, and as such behave similarly.
They are stable across Methods II--IV for the $A$, $B$ and $C$ pairs, though the $D$ and $E$ matrix elements show strong configuration dependence and are thus less accurately determined.
Since 
$\kappa/Q_W \sim 10^{-3}$, 
the nuclear-spin-dependent contribution to the $\Delta J=0$ amplitudes is a small correction, separable only through its $F$ dependence, Eq.~\eqref{eq:HkF}.
On the other hand, the $\Delta J=1$ pair $E$--$E^*$ may only be mixed by $H^{\kappa}_W$, with no nuclear-spin-independent background, and has the largest matrix element of all the pairs.
However, the $^7\!D_4\to{}^9\!G^o_5$ $E1$ transition is spin-forbidden, so its amplitude arises only through small, poorly determined admixtures into $^7\!D_4$, and varies by more than an order of magnitude between methods (Table~\ref{tab:E1}).
Nuclear-spin-dependent parity violation via $E$--$E^*$ is thus both small and uncertain, and we do not pursue it further.

For $^{148}$Sm, there are two enhanced PNC amplitudes from the ground state:
the $^7\!F_0\to{}^9\!F_1$ (`$g0\to A$') transition, enhanced by mixing with the nearby $^9\!G_1^o$ state, and the $^7\!F_0\to{}^7\!G_1$ (`$g0\to D$') transition, enhanced by mixing with the nearby $^7\!G_1^o$ state. 
The respective PNC amplitudes 
are:
\begin{align}
    E_{\rm PV}(g0-A) &= 2.84\times10^{-11}(iQ_W/N)\\
    E_{\rm PV}(g0-D) &= 7.99\times10^{-11}(iQ_W/N).
\end{align}
The transitions from the metastable excited members of the $^7\!F$ ground multiplet are more strongly enhanced, owing to the smaller energy splittings of the $B$ and $C$ pairs (Table~\ref{tab:pairs}), and larger matrix elements, in particular:
\begin{align}
    E_{\rm PV}(g1-B) &= 34.3\times10^{-11}(iQ_W/N)\\
    E_{\rm PV}(g2-C) &= 130\times10^{-11}(iQ_W/N).
\end{align}
The latter two transitions also have the benefit that the theoretical accuracy is (relatively) high; for both transitions, the relevant E1 and PNC matrix elements are stable across approximations, with estimated theory uncertainty at the $\sim10\%$ level, based on the spread of calculations between methods II--IV.

\begin{table}
\begin{ruledtabular}
\caption{Reduced PNC matrix elements, absolute values in units of $i\,10^{-15}\,Q_W$. The dominant contribution comes from $4f^66s^2$ and $4f^65d6p$ mixing into the even and odd levels, respectively. Without directly accounting for this mixing the matrix elements are only significantly different from zero due to small RPA corrections; after including the mixing, the RPA makes only a modest contribution.}
\label{tab:PNC}
\begin{tabular}{lclc r D{.}{.}{1.3}D{.}{.}{1.3}D{.}{.}{1.3} D{.}{.}{1.3} D{.}{.}{1.3}}
    \multicolumn{4}{c}{Transition}   
        & \multicolumn{2}{c}{I} 
        & \multicolumn{2}{c}{II} 
        & \multicolumn{1}{c}{III}
        & \multicolumn{1}{c}{IV}\\
\cline{1-4}\cline{5-6}\cline{7-8}
    \multicolumn{2}{c}{$4f^66s5d$}&\multicolumn{2}{c}{$4f^66s6p$}&\multicolumn{1}{c}{CI}&\multicolumn{1}{c}{RPA}&\multicolumn{1}{c}{CI}&\multicolumn{1}{c}{RPA}&\multicolumn{1}{c}{RPA}&\multicolumn{1}{c}{RPA}   \\
    \hline
    $A$  & $^9\!F_1$ & $A^*$ &$^9\!G^o_1$ & \tablenotemark[1]0.0 & 0.059  & 0.458  & 0.491  & 0.264  & 0.284 \\
    $B$  & $^9\!F_2$ & $B^*$ &$^9\!G^o_2$ & 0.0  & 0.382 & 1.650 & 1.591 & 1.529 & 1.591 \\
    $C$  & $^9\!F_3$ & $C^*$ &$^9\!G^o_3$ & 0.0 & 0.410  & 1.919 & 1.885 & 1.695 & 1.748 \\
    $D$  & $^7\!G_1$ & $D^*$ &$^7\!G^o_1$ & 0.0  & 0.105 & 0.390 & 0.533 & 1.074 & 1.037 \\
\end{tabular}
\end{ruledtabular}
\tablenotetext[1]{0.0 means below precision of the table.}
\end{table}

\begin{table}
\begin{ruledtabular}
\caption{Reduced matrix elements of the (electronic part of the) nuclear-spin-dependent parity-violating interaction $H^{\kappa}_W$, Eq.~\eqref{eq:Hk-red}, absolute values in units of $i\,10^{-15}\,\kappa$.
The hyperfine-resolved mixing follows from Eq.~\eqref{eq:HkF}.
}
\label{tab:anapole}
\begin{tabular}{lclc r D{.}{.}{1.3}D{.}{.}{1.3}D{.}{.}{1.3} D{.}{.}{1.3} D{.}{.}{1.3}}
    \multicolumn{4}{c}{Transition}   
        & \multicolumn{2}{c}{I} 
        & \multicolumn{2}{c}{II} 
        & \multicolumn{1}{c}{III}
        & \multicolumn{1}{c}{IV}\\
\cline{1-4}\cline{5-6}\cline{7-8}
    \multicolumn{2}{c}{$4f^66s5d$}&\multicolumn{2}{c}{$4f^66s6p$}&\multicolumn{1}{c}{CI}&\multicolumn{1}{c}{RPA}&\multicolumn{1}{c}{CI}&\multicolumn{1}{c}{RPA}&\multicolumn{1}{c}{RPA}&\multicolumn{1}{c}{RPA}   \\
    \hline
    $A$  & $^9\!F_1$ & $A^*$ &$^9\!G^o_1$ & \tablenotemark[1]0.0 & 0.176 & 0.446 & 0.693 & 0.613 & 0.724 \\
    $B$  & $^9\!F_2$ & $B^*$ &$^9\!G^o_2$ & 0.0 & 0.569 & 2.365 & 3.510 & 3.152 & 3.187 \\
    $C$  & $^9\!F_3$ & $C^*$ &$^9\!G^o_3$ & 0.0 & 0.799 & 2.197 & 3.529 & 3.149 & 3.339 \\
    $D$  & $^7\!G_1$ & $D^*$ &$^7\!G^o_1$ & 0.0 & 0.994 & 1.912 & 0.377 & 0.340 & 0.086 \\
\smallspace
    $E$  & $^7\!D_4$ & $E^*$ &$^9\!G^o_5$ & 0.0 & 0.414 & 1.946 & 2.904 & 5.799 & 4.368 \\
\end{tabular}
\end{ruledtabular}
\tablenotetext[1]{0.0 means below precision of the table.}
\end{table}

\section{Prospects for APV measurement}
\label{sec:prospects}

\subsection{Optical rotation}
\label{sec:optical-rotation}

The previous searches for APV in Sm are the optical-rotation experiments of Refs.~\cite{Wolfenden:1993.26.1379, Lucas:1998.58.3457}.
The measured quantity is the ratio of the APV amplitude $E_{\rm PV}$ to the magnetic dipole ($M1$) amplitude $\mathcal{M}$ of the same transition~\cite{Khriplovich:1974.20.315, Khriplovich:1991, Ginges:2003qt},
\[
  R = \mathrm{Im}\left[{E_{\rm PV}}/{\mathcal{M}}\right].
\]
Lucas {\em et al.}~\cite{Lucas:1998.58.3457} measured $R$ for five $M1$ transitions within the ground configuration, $4f^66s^2\,^7\!F_{J'} \to {}^5\!D_J$, whose upper levels have opposite-parity neighbours at $\Delta E \gtrsim 200$\,cm$^{-1}$.
For all five the parity-violating amplitude is consistent with zero; the most precise result, on the 662-nm transition, is $R_{662} = 2.1(1.8)\times10^{-8}$.

In the present case, when the parity mixing is dominated by a single level of opposite parity close to the upper level, we have
\begin{align}\label{eq:R}
  R &\approx \mathrm{Im}\left[
    \frac{\matel{X}{H^Q_W}{X^*}\,\matel{X^*}{d_z}{g_i}}
         {(E_{X}-E_{X^*})\,\matel{X}{\mu_z}{g_i}}
      \right] \\
    &=
    \frac{2}{\alpha}\,\frac{1}{\sqrt{2J_X+1}}\,
    \frac{\redmatel{X}{H^Q_W}{X^*}\;\redmatel{X^*}{\v{d}}{g_i}}
       {(E_X - E_{X^*})\;\redmatel{X}{\v{\mu}/\mu_B}{g_i}}.
\end{align}
The near-degenerate pairs listed in Table~\ref{tab:pairs} have energy denominators smaller by a factor of $10$--$50$ compared to the transitions studied in Ref.~\cite{Lucas:1998.58.3457}, offering potential for enhancement.
At the same time, their $M1$ transitions $g_i \to X$ are much weaker, since they are forbidden in the non-relativistic single-configuration limit by the change of orbital ($6s \to 5d$) and, for the ${}^9\!F$ levels $A$--$C$, also by the change of spin ($^7\!F \to {}^9\!F$).
The M1 lines of Ref.~\cite{Lucas:1998.58.3457} are internal to $4f^66s^2$ and forbidden by spin only.
We calculate the relevant M1 matrix elements in the same approximations as above, shown in Table~\ref{tab:M1}.
Like the parity-violating amplitudes, they are generated entirely by configuration mixing and core polarisation: in the smallest CI space the amplitude is almost entirely due to core polarisation, while with explicit configuration mixing it grows by an order of magnitude and the RPA correction falls to a few per cent for the larger amplitudes.
Methods III and IV agree to about $10\%$ for most transitions, though $g3$--$B$ and $g0$--$D$ are dominated by cancellations and $g2$--$D$ is unstable between methods, so are correspondingly less certain.
The amplitudes are $\sim\!10^{-3}\,\mu_B$, compared to $\sim\!10^{-1}\,\mu_B$ for the lines of Ref.~\cite{Lucas:1998.58.3457}.

The corresponding $E2$ amplitudes are given in Table~\ref{tab:E2}.
While most of these are spin-forbidden, unlike $M1$, the $E2$ transition $6s\to5d$ is not forbidden by the change of radial orbital, and the amplitudes are of order $1\,|e|a_0^2$.
Methods III and IV agree to within $20\%$, except for $g2$--$B$ and $g4$--$C$, which are small and impacted by cancellations.
The resulting $E2$ transition rates exceed the $M1$ rates by factors of $\sim\!10^2$--$10^4$.

\begin{table}
\begin{ruledtabular}
\caption{Reduced $M1$ matrix elements (absolute values, units $10^{-3}\mu_B$) between the $4f^66s^2\,^7\!F$ ground multiplet and the even-parity members of the near-degenerate pairs.
Both the $M1$ operator and the RPA equations are evaluated at $\omega=0$.
}
\label{tab:M1}
\begin{tabular}{lclc D{.}{.}{1.4}D{.}{.}{1.4} D{.}{.}{1.3}D{.}{.}{1.3} D{.}{.}{1.3} D{.}{.}{1.3}}
    \multicolumn{4}{c}{Transition}
        & \multicolumn{2}{c}{I}
        & \multicolumn{2}{c}{II}
        & \multicolumn{1}{c}{III}
        & \multicolumn{1}{c}{IV}\\
\cline{1-4}\cline{5-6}\cline{7-8}
    \multicolumn{2}{c}{$4f^66s^2$}&\multicolumn{2}{c}{$4f^66s5d$}&\multicolumn{1}{c}{CI}&\multicolumn{1}{c}{RPA}&\multicolumn{1}{c}{CI}&\multicolumn{1}{c}{RPA}&\multicolumn{1}{c}{RPA}&\multicolumn{1}{c}{RPA}   \\
    \hline
    $g0$ & $^7\!F_0$ & $A$ & $^9\!F_1$ & 0.0014 & 0.1358 & 2.388 & 2.525 & 2.824 & 2.860 \\
    $g1$ & $^7\!F_1$ & $A$ & $^9\!F_1$ & 0.0017 & 0.1710 & 1.069 & 1.241 & 1.674 & 1.790 \\
    $g2$ & $^7\!F_2$ & $A$ & $^9\!F_1$ & 0.0010 & 0.1031 & 3.636 & 3.532 & 2.661 & 2.228 \\
\smallspace
    $g1$ & $^7\!F_1$ & $B$ & $^9\!F_2$ & 0.0007 & 0.0709 & 2.457 & 2.386 & 1.979 & 1.788 \\
    $g2$ & $^7\!F_2$ & $B$ & $^9\!F_2$ & 0.0007 & 0.0656 & 1.683 & 1.617 & 1.334 & 1.209 \\
    $g3$ & $^7\!F_3$ & $B$ & $^9\!F_2$ & 0.0037 & 0.3692 & 0.310 & 0.051 & 0.112 & 0.219 \\
\smallspace
    $g2$ & $^7\!F_2$ & $C$ & $^9\!F_3$ & 0.0010 & 0.1008 & 2.314 & 2.212 & 1.869 & 1.680 \\
    $g3$ & $^7\!F_3$ & $C$ & $^9\!F_3$ & 0.0021 & 0.2105 & 1.838 & 1.629 & 1.264 & 1.161 \\
    $g4$ & $^7\!F_4$ & $C$ & $^9\!F_3$ & 0.0032 & 0.3264 & 0.310 & 0.628 & 0.511 & 0.485 \\
\smallspace
    $g0$ & $^7\!F_0$ & $D$ & $^7\!G_1$ & 0.0002 & 0.0239 & 1.701 & 1.866 & 0.593 & 0.205 \\
    $g1$ & $^7\!F_1$ & $D$ & $^7\!G_1$ & 0.0010 & 0.1040 & 1.576 & 1.596 & 2.646 & 2.917 \\
    $g2$ & $^7\!F_2$ & $D$ & $^7\!G_1$ & 0.0008 & 0.0762 & 0.916 & 1.016 & 5.623 & 3.364 \\
\end{tabular}
\end{ruledtabular}
\end{table}

\begin{table}
\begin{ruledtabular}
\caption{Reduced $E2$ matrix elements (absolute values, units $|e|a_0^2$) between the $4f^66s^2\,^7\!F$ ground multiplet and the even-parity members of the near-degenerate pairs.
$E2$ is forbidden for the $J=0\to1$ transitions $g0$--$A$ and $g0$--$D$.
}
\label{tab:E2}
\begin{tabular}{lclc D{.}{.}{1.3}D{.}{.}{1.3} D{.}{.}{1.3} D{.}{.}{1.3} D{.}{.}{1.3}}
    \multicolumn{4}{c}{Transition}
        & \multicolumn{2}{c}{I}
        & \multicolumn{1}{c}{II}
        & \multicolumn{1}{c}{III}
        & \multicolumn{1}{c}{IV}\\
\cline{1-4}\cline{5-6}
    \multicolumn{2}{c}{$4f^66s^2$}&\multicolumn{2}{c}{$4f^66s5d$}&\multicolumn{1}{c}{CI}&\multicolumn{1}{c}{RPA}&\multicolumn{1}{c}{RPA}&\multicolumn{1}{c}{RPA}&\multicolumn{1}{c}{RPA}   \\
    \hline
    $g0$ & $^7\!F_0$ & $A$ & $^9\!F_1$ & \multicolumn{1}{c}{---} & \multicolumn{1}{c}{---} & \multicolumn{1}{c}{---} & \multicolumn{1}{c}{---} & \multicolumn{1}{c}{---} \\
    $g1$ & $^7\!F_1$ & $A$ & $^9\!F_1$ & 2.590 & 2.624 & 2.615 & 5.528 & 5.479 \\
    $g2$ & $^7\!F_2$ & $A$ & $^9\!F_1$ & 3.294 & 3.336 & 3.361 & 6.935 & 6.728 \\
    \smallspace
    $g1$ & $^7\!F_1$ & $B$ & $^9\!F_2$ & 0.774 & 0.785 & 0.817 & 1.679 & 1.667 \\
    $g2$ & $^7\!F_2$ & $B$ & $^9\!F_2$ & 0.001 & 0.002 & 0.008 & 0.484 & 0.362 \\
    $g3$ & $^7\!F_3$ & $B$ & $^9\!F_2$ & 0.300 & 0.302 & 0.290 & 0.701 & 0.597 \\
    \smallspace
    $g2$ & $^7\!F_2$ & $C$ & $^9\!F_3$ & 0.865 & 0.878 & 0.900 & 1.252 & 1.235 \\
    $g3$ & $^7\!F_3$ & $C$ & $^9\!F_3$ & 0.408 & 0.407 & 0.399 & 0.647 & 0.645 \\
    $g4$ & $^7\!F_4$ & $C$ & $^9\!F_3$ & 0.219 & 0.222 & 0.228 & 0.105 & 0.152 \\
    \smallspace
    $g0$ & $^7\!F_0$ & $D$ & $^7\!G_1$ & \multicolumn{1}{c}{---} & \multicolumn{1}{c}{---} & \multicolumn{1}{c}{---} & \multicolumn{1}{c}{---} & \multicolumn{1}{c}{---} \\
    $g1$ & $^7\!F_1$ & $D$ & $^7\!G_1$ & 1.856 & 1.881 & 5.067 & 9.778 & 8.887 \\
    $g2$ & $^7\!F_2$ & $D$ & $^7\!G_1$ & 4.139 & 4.193 & 3.907 & 8.747 & 9.836
\end{tabular}
\end{ruledtabular}
\end{table}

To estimate the size of the APV observable $R$, we take $Q_W = q_nN + q_pZ \approx -80.0$ for $^{148}$Sm, where $q_n$ and $q_p$ are the neutron and proton weak charges~\cite{Dzuba:2605.26378, Flambaum:2026dhv}.
The resulting values are given in Table~\ref{tab:R}, together with the APV amplitudes $E_{\rm PV}$ themselves.

\begin{table*}
\begin{ruledtabular}
\caption{Reduced parity violation amplitudes $E_{\rm PV}$, Eq.~\eqref{eq:Epv-red}, and optical-rotation ratios $R$ for $M1$ transitions from the $4f^66s^2\,^7\!F$ ground multiplet to the even-parity members of the near-degenerate pairs of Table~\ref{tab:pairs}, for $^{148}$Sm ($Q_W\simeq-80.0$).
Also shown are the relevant electric dipole ($E1$), magnetic dipole ($M1$), and the electric quadrupole ($E2$) matrix elements, and the vector transition polarisability $\beta$ of the $g$--$X$ transition, Eq.~\eqref{eq:beta}, in atomic units ($a_0^3$).
The wavelength $\lambda$ is that of the $g$--$X$ APV transition; the energy splitting $\Delta E$ is for the $X^*$--$X$ pair of close levels which enhance the APV amplitude.
The $R$ entries for $g3$--$B$, $g4$--$C$ and $g0$--$D$ rely on cancellation-dominated $\mu$ and are correspondingly less certain.
}
\label{tab:R}
    \begin{tabular}{ll D{.}{.}{3.1} D{.}{.}{3.2} D{.}{.}{1.3} D{.}{.}{1.3} D{.}{.}{1.2} D{.}{.}{2.3} D{.}{.}{3.2} D{.}{.}{3.2} D{.}{.}{2.2}}
     \multicolumn{2}{c}{Transition} & \multicolumn{1}{c}{$\lambda$} & \multicolumn{1}{c}{$|\Delta E|$}
     & \multicolumn{1}{c}{$|\redmatel{g_i}{\v{d}_{\rm E1}}{X^*}|$} & \multicolumn{1}{c}{$|\redmatel{X}{\v{d}_{\rm E1}}{X^*}|$} & \multicolumn{1}{c}{$|\redmatel{g_i}{\v{\mu}_{\rm M1}}{X}|$} & \multicolumn{1}{c}{$|\redmatel{g_i}{q_{\rm E2}}{X}|$} & \multicolumn{1}{c}{$|\beta|$}
     & \multicolumn{1}{c}{$|E_{\rm PV}|$}
     & \multicolumn{1}{c}{$|R|$} \\
     \multicolumn{2}{c}{} & \multicolumn{1}{c}{(nm)} & \multicolumn{1}{c}{(cm$^{-1}$)}
     & \multicolumn{1}{c}{($|e|a_0$)} & \multicolumn{1}{c}{($|e|a_0$)} & \multicolumn{1}{c}{($10^{-3}\mu_B$)} & \multicolumn{1}{c}{($|e|a_0^2$)} & \multicolumn{1}{c}{($a_0^3$)}
     & \multicolumn{1}{c}{($10^{-11}|e|a_0$)}
     & \multicolumn{1}{c}{($10^{-5}$)} \\
    \hline
    \smallspace
    $g0$~$^7\!F_0$ & $A$~$^9\!F_1$ & 712.9 & 26.95 & 0.247 & 0.028 & 2.86 & \multicolumn{1}{c}{---} & 13.3 & 2.64 & 0.25 \\
    $g1$~$^7\!F_1$ & $A$~$^9\!F_1$ & 728.1 & 26.95 & 0.032 & 0.028 & 1.79 & 5.48 & 0.86 & 0.34 & 0.05 \\
    $g2$~$^7\!F_2$ & $A$~$^9\!F_1$ & 756.7 & 26.95 & 0.163 & 0.028 & 2.23 & 6.73 & 4.4 & 1.74 & 0.21 \\
    \smallspace
    $g1$~$^7\!F_1$ & $B$~$^9\!F_2$ & 710.6 & 15.00 & 0.383 & 0.153 & 1.79 & 1.67 & 105 & 31.9 & 4.89 \\
    $g2$~$^7\!F_2$ & $B$~$^9\!F_2$ & 737.8 & 15.00 & 0.063 & 0.153 & 1.21 & 0.36 & 5.8 & 5.25 & 1.19 \\
    $g3$~$^7\!F_3$ & $B$~$^9\!F_2$ & 776.6 & 15.00 & 0.133 & 0.153 & 0.22 & 0.60 & 24.3 & 11.1 & 13.9 \\
    \smallspace
    $g2$~$^7\!F_2$ & $C$~$^9\!F_3$ & 708.8 &  4.62 & 0.483 & 0.306 & 1.68 & 1.24 & 579 & 121 & 19.8 \\
    $g3$~$^7\!F_3$ & $C$~$^9\!F_3$ & 744.6 &  4.62 & 0.085 & 0.306 & 1.16 & 0.65 & 25.5 & 21.3 & 5.04 \\
    $g4$~$^7\!F_4$ & $C$~$^9\!F_3$ & 790.7 &  4.62 & 0.094 & 0.306 & 0.49 & 0.15 & 84.5 & 23.6 & 13.3 \\
    \smallspace
    $g0$~$^7\!F_0$ & $D$~$^7\!G_1$ & 639.4 & 10.75 & 0.076 & 1.347 & 0.20 & \multicolumn{1}{c}{---} & 493 & 7.43 & 9.94 \\
    $g1$~$^7\!F_1$ & $D$~$^7\!G_1$ & 651.6 & 10.75 & 0.085 & 1.347 & 2.92 & 8.89 & 275 & 8.31 & 0.78 \\
    $g2$~$^7\!F_2$ & $D$~$^7\!G_1$ & 674.4 & 10.75 & 0.010 & 1.347 & 3.36 & 9.84 & 32 & 0.98 & 0.08
    \end{tabular}
\end{ruledtabular}
\end{table*}

The ratios are very large, up to $|R| = 2\times10^{-4}$ for $g2 \to C$, three orders of magnitude above the $|R| \sim 10^{-7}$ of Bi, Pb, and Tl~\cite{Ginges:2003qt}.
This is, however, almost entirely a consequence of the small $M1$ amplitudes.

In experiment, the polarization rotation angle $\phi$ in $M1$ transition at a given optical depth $\tau =x/l_a$ is $\phi \sim  \tau R$, where $l_a$ is the absorption length and $x$ is the thickness of the sample~\cite{Lucas:1998.58.3457,Khriplovich:1991}. A maximal value of signal-to-noise ratio may be achieved for $\tau \sim 1$ (corresponding to $\phi \sim R$) since for large $\tau$ all light is absorbed. 
However, the absorption length is inversely proportional to $|\mathcal{M}|^2$, so for small $|\mathcal{M}|$ value $\tau \sim 1$ can be hard to achieve. In this case $\phi \propto R |\mathcal{M}|^2  = \mathrm{Im}(E_{\rm PV}\mathcal{M})$~\cite{Lucas:1998.58.3457,Khriplovich:1991}. Note that equation $\phi\propto \mathrm{Im}(E_{\rm PV}\mathcal{M})$ is valid even in the presence of E2 amplitude which reduces the absorption length.

For $g2 \to C$, we find $R|\mathcal{M}|^2 = 6\times10^{-10}\,\mu_B^2$.
For comparison, the uncertainty of the 662-nm result of Ref.~\cite{Lucas:1998.58.3457}, $\delta R = 1.8\times10^{-8}$ (with $|\mathcal{M}| = 0.47\,\mu_B$~\cite{Lucas:1998.58.3457}), corresponds to $\delta R\,|\mathcal{M}|^2 = 4\times10^{-9}\,\mu_B^2$.
Despite the enhancement of $E_{\rm PV}$, optical rotation on the near-degenerate pairs is therefore not necessarily more favorable than on the lines already studied.

\subsection{Stark interference}
\label{sec:stark}

The enhancement may be better exploited by a Stark-interference measurement,
in which $E_{\rm PV}$ interferes with a Stark-induced $E1$ amplitude $\beta\mathcal{E}$.
The figure of merit is then $E_{\rm PV}$, and the transition rate is determined by Stark amplitude.
Both are enhanced by the same small energy denominator, so the rate is large, while the relative size of the interference term, $\zeta/\beta\mathcal{E}$, is independent of $\Delta E$.
The largest amplitude of Table~\ref{tab:R} ($g2 \to C$) is of the same order as the largest measured to date in Yb~\cite{Tsigutkin:2009zz, Antypas:2018mxf}.

Such a measurement can follow the scheme used for Yb~\cite{Tsigutkin:2009zz,Tsigutkin:2010.81.032114}, and recently discussed for anapole search in Sm~\cite{Aramyan:2026eij}.
A static electric field $\v{\mathcal{E}}$ is applied parallel to laser beam, with a perpendicular magnetic field that defines the quantisation axis, $z$.
The laser is linearly polarised, with polarisation vector $\v{\epsilon}$ at an angle $\theta$ to the magnetic field
\[
    [\v{\mathcal{E}}\times\v{\epsilon}]_z = \mathcal{E}\sin\theta.
\]

The electric field mixes $X$ with its near-degenerate partner $X^*$, which induces an $E1$ amplitude for the $g\to X$ transition.
Following the convention used for Yb, we write the sum of the vector Stark-induced and PNC amplitudes for the transition between the Zeeman sublevels $m_g$ and $m_X$ as~\cite{Tsigutkin:2010.81.032114}
\begin{equation}\label{eq:Astark}
    A = i\,(-1)^{q}\big[\beta\,[\v{\mathcal{E}}\times\v{\epsilon}]_{-q} + \zeta\,\epsilon_{-q}\big]
    \langle J_g m_g;1q|J_X m_X\rangle,
\end{equation}
where $q=m_X-m_g$ ($=0$ for $z$ component), which defines the vector transition polarisability $\beta$, and
$\zeta \equiv {\rm Im}\,E_{\rm PV}/\sqrt{2J_X+1}$.
Keeping only the contribution of the near-degenerate level,
\begin{multline}\label{eq:beta}
    \beta \approx (-1)^{J_g+J_X+1}\sqrt{\frac{3}{2(2J_X+1)}}
    \begin{Bmatrix} 1 & 1 & 1 \\ J_g & J_X & J_X \end{Bmatrix}
    \\
    \times
    \frac{\redmatel{X}{\v{d}}{X^*}\,\redmatel{X^*}{\v{d}}{g}}{E_X-E_{X^*}},
\end{multline}
with values given in Table~\ref{tab:R} [note:
$a_0^3 = 1.945\times10^{-10}\,|e|a_0/({\rm V/cm})$].
The PNC amplitude has the same energy denominator and the same $g\to X^*$ matrix element, so the ratio $E_{\rm PV}/\beta$ depends only on the weak and $E1$ matrix elements within the pair.

For the $\Delta m=0$ components, which are resolved by the magnetic field, Eq.~\eqref{eq:Astark} gives the rate, to first order in $\zeta$,
\begin{equation}\label{eq:R0}
    |A|^2 \propto \beta^2\mathcal{E}^2\sin^2\theta + 2\,\zeta\beta\,\mathcal{E}\sin\theta\cos\theta,
\end{equation}
which is the same as for Yb~\cite{Tsigutkin:2009zz}.
(For $J_g=J_X$ the $m=0\to0$ component vanishes.)
The interference term is linear in $\mathcal{E}$, and can be isolated in the same way, by modulating the electric field.
For $g2\to C$, 
the vector transition polarisability $\beta$ is about five times larger than in Yb.

Unlike the $J=0\to1$ transition used in Yb, most of the transitions considered here also have a tensor Stark-induced amplitude and an $E2$ amplitude (Table~\ref{tab:R}).
Both are of rank 2, and vanish for $\Delta m=0$ in this geometry ($\v{\mathcal{E}}\parallel\v{k}\perp\hat{\v{z}}$), so do not affect Eq.~\eqref{eq:R0}.
For $\Delta m=0$, each amplitude is proportional to the $z$ ($q=0$) component of the tensor formed from the corresponding fields:
\begin{align*}
    \text{PNC:} &\quad \epsilon_z = \cos\theta, \\
    \text{vector Stark:} &\quad [\v{\mathcal{E}}\times\v{\epsilon}]_z = \mathcal{E}\sin\theta, \\
    \text{tensor Stark:} &\quad 3\mathcal{E}_z\epsilon_z - \v{\mathcal{E}}\cdot\v{\epsilon} = 0, \\
    E2: &\quad 3k_z\epsilon_z - \v{k}\cdot\v{\epsilon} = 0,
\end{align*}
where $\v{k}$ is the wavevector of the laser.
The last two vanish for all $\theta$, since $\v{\mathcal{E}}$ and $\v{k}$ are perpendicular to both the $z$ axis and $\v{\epsilon}$.
The interference term in Eq.~\eqref{eq:R0} corresponds to the same P-odd rotational invariant as in Yb~\cite{Tsigutkin:2009zz},
\[
    (\v{\epsilon}\cdot\hat{\v{z}})\,([\v{\mathcal{E}}\times\v{\epsilon}]\cdot\hat{\v{z}})
    = \mathcal{E}\sin\theta\cos\theta,
\]
where $\hat{\v{z}}$ is the direction of the magnetic field.
The $g0\to A$ and $g0\to D$ transitions are $J=0\to1$, and have neither tensor nor $E2$ amplitudes regardless of the geometry, as in Yb.

The availability of many enhanced APV amplitudes in the same system also presents a good opportunity for measurements that may control both systematics and theoretical uncertainties.
Several of the larger amplitudes, e.g., $g1\to B$, $g2\to C$, and $g3\to C$, are at similar optical wavelengths (711, 709, and 745\,nm).
Transitions to the same pair share the same PNC matrix element, so the ratio of their amplitudes depends only on the $E1$ amplitudes, providing a check of both theory and experimental systematics.

Moreover, the measured asymmetry
$\zeta/\beta$
depends on the lower level only through the angular factors in Eq.~\eqref{eq:beta}, since the $g\to X^*$ matrix element and the energy denominator are common to $\zeta$ and $\beta$ and cancel.
The ratio of the asymmetries for transitions to the same level $X$ is therefore purely geometric, assuming the near-degenerate level dominates $\beta$.
This provides a check of systematics that is (nearly) independent of atomic theory.

\section{Isotope chain and Neutron Skin}\label{sec:neutronskin}

Across a chain of isotopes, ratios of APV amplitudes can be formed in which the atomic theory cancels to a large extent, leaving a result that depends primarily on the ratio of nuclear weak charges~\cite{Dzuba:1986.1.243}.
Such approach has been used for measurements on APV in Yb \cite{Antypas:2018mxf}.
Samarium is particularly well suited to this approach, possessing several stable isotopes, including five with zero nuclear spin.

The weak Hamiltonian $H^Q_W$ is proportional to the nuclear density $\rho_N(r)$, which we have so far taken to be common to protons and neutrons.
In reality, the weak charge is carried almost entirely by the neutrons, and the neutron distribution is typically more extended than the proton distribution; the difference $\delta R = R_n - R_{p}$ is known as the neutron skin~\cite{Fortson:1990zza}. 
The proton distribution is accurately known from electron scattering, whereas the neutron distribution is not, and the resulting nuclear-structure uncertainty is the main limitation on the isotope-ratio scheme~\cite{Derevianko:2001uq, Brown:2008ib, Viatkina:2019wsz}.
To account for this, the nuclear density in $H^Q_W$ is replaced by the weighted sum~\cite{Dzuba:2605.26378}
\begin{equation}\label{eq:rhow}
    \tilde\rho(r) = \frac{q_n N \rho_n(r) + q_p Z \rho_p(r)}{Q_W},
\end{equation}
where 
$q_n \simeq -0.98$ and $q_p \simeq 0.072$ 
are the neutron and proton weak charges, and the proton and neutron densities $\rho_p$ and $\rho_n$ are separately normalised to 1~\cite{Dzuba:2605.26378, Flambaum:2026dhv}.

The dependence of the weak matrix element on the nuclear charge radius $R$ and the neutron skin is well described by~\cite{Dzuba:2605.26378}
\begin{equation}\label{eq:skin}
    \matel{6s_{1/2}}{h_W}{6p_{1/2}} \propto Q_W \left(1 + k\,\frac{\delta R}{R}\right) R^{\beta},
\end{equation}
where the parameters $k$ and $\beta$ are found by fitting numerical calculations in which $R_n$ and $c_{F}$ are varied independently.
This single-particle matrix element dominates the Sm parity-violating amplitudes.
The radius $R$ may be taken to be either the half-density radius of the Fermi distribution, $c_{F}$, or the root-mean-square radius, $R_{\rm rms}$; the two are related to high accuracy by $R_{\rm rms}^2 = \tfrac{3}{5}c_{F}^2 + 3.785\,\mathrm{fm}^2$~\cite{Viatkina:2019wsz}, and the fitted parameters differ between the two conventions.
Our values are given in Table~\ref{tab:skin}.

\begin{table}
\begin{ruledtabular}
\caption{Parameters $k$ and $\beta$ of Eq.~\eqref{eq:skin} for the $\matel{6s_{1/2}}{h_W}{6p_{1/2}}$ matrix element in Sm, obtained by fitting numerical calculations, for the two conventions for the nuclear radius $R$. The corresponding values for Sn ($Z=50$)~\cite{Dzuba:2605.26378} are shown for comparison.}
\label{tab:skin}
\begin{tabular}{l D{.}{.}{1.4}D{.}{.}{2.4} D{.}{.}{1.4}D{.}{.}{2.4}}
     & \multicolumn{2}{c}{Sm ($Z=62$)} & \multicolumn{2}{c}{Sn ($Z=50$)~\cite{Dzuba:2605.26378}} \\
    \cline{2-3}\cline{4-5}
     & \multicolumn{1}{c}{$k$} & \multicolumn{1}{c}{$\beta$}
     & \multicolumn{1}{c}{$k$} & \multicolumn{1}{c}{$\beta$} \\
    \hline
    \smallspace
    $c_{F}$         & 0.0876 & -0.201 & 0.0561 & -0.1224 \\
    $R_{\rm rms}$ & 0.103  & -0.235 & 0.0672 & -0.1482
\end{tabular}
\end{ruledtabular}
\end{table}

For a uniformly charged nuclear ball, $\beta = 2(\gamma-1)$ with $\gamma = \sqrt{1-(Z\alpha)^2}$~\cite{Viatkina:2019wsz}; for Sm, this estimate gives $\beta \simeq -0.22$, which lies between our two fitted values, as expected.
The sensitivity to the neutron skin scales as $Z^2\alpha^2$~\cite{Dzuba:2605.26378}.
The ratio of our $k$ to that of Sn, $0.103/0.0672 = 1.53$, closely matches $(62/50)^2 = 1.54$.

For a pair of isotopes 1 and 2, Eq.~\eqref{eq:skin} gives the ratio of their weak matrix elements, $W \equiv \matel{6s}{h_W}{6p_{1/2}}$, as~\cite{Dzuba:2605.26378}
\begin{multline}\label{eq:ratio}
  \frac{W_1}{W_2} =
    \frac{Q_{W,1}}{Q_{W,2}}
    \left(1 + \frac{\Delta Q_{W,1}}{Q_{W,1}} - \frac{\Delta Q_{W,2}}{Q_{W,2}}\right)\\
    \times \left(1 + F_{\rm ns}\right)
    \left(\frac{R_1}{R_2}\right)^{\beta},
\end{multline}
where $\Delta Q_W$ denotes a hypothetical contribution to the weak charge from a new contact interaction (e.g., beyond-Standard-Model heavy $Z$-like boson), and
\begin{equation}\label{eq:Fns}
  F_{\rm ns} = k\left(\frac{\delta R_1}{R_1} - \frac{\delta R_2}{R_2}\right)
\end{equation}
is the neutron-skin factor.
Here, only the \emph{difference} in the relative neutron skin between the two isotopes enters $F_{\rm ns}$, so the effect is considerably smaller than the neutron-skin correction to a single-isotope amplitude.
For $F_{\rm ns}$ to be separable from a new-physics contribution $\Delta Q_W$, it must either be small or known to sufficient accuracy.
Since $k$ is only about $50\%$ larger for Sm than for Sn, where $F_{\rm ns}$ was found to lie below the $10^{-3}$ level~\cite{Dzuba:2605.26378}, we expect the neutron skin to be controllable at a comparable level in Sm.

\begin{table*}[]
\begin{ruledtabular}
\caption{
Reduced matrix elements of the Yukawa parity-violating interaction $H_Y$ (in units of $i\,g_{\rm YPV}\,a_0^{-1}$ with $g_{\rm YPV}$ in atomic units of $E_h a_0$) for the near-degenerate pairs $A$--$D$ as a function of the Yukawa range parameter $\mu$ (in $a_0^{-1}$) and corresponding mediator mass $M_Y = \mu\hbar/c$.
Notation: $x\,[-n]$ means $x\times10^{-n}$.
}
\label{tab:Yukawa}
\begin{tabular}{llllrrrrrrrr}
    \multicolumn{4}{r}{$\mu$ ($a_0^{-1}$):}        & \multicolumn{1}{c}{0.1}      & \multicolumn{1}{c}{1}         & \multicolumn{1}{c}{10}        & \multicolumn{1}{c}{$10^2$}  & \multicolumn{1}{c}{$10^3$} & \multicolumn{1}{c}{$10^4$} & \multicolumn{1}{c}{$10^5$} & \multicolumn{1}{c}{$10^6$} \\
    \multicolumn{4}{r}{$M_Y$ (MeV/$c^2$):}         & 3.73$\cdot10^{-4}$& 3.73$\cdot10^{-3}$  & 3.73$\cdot10^{-2}$  & 3.73$\cdot10^{-1}$  & 3.73 & 3.73$\cdot10^1$ & 3.73$\cdot10^2$ & 3.73$\cdot10^3$ \\
    \hline
    \multicolumn{2}{c}{$4f^66s5d$}&\multicolumn{2}{c}{$4f^66s6p$}&&&&&&&&\\
    \cline{1-2}\cline{3-4}
    \smallspace
    $A$ & $^9\!F_1$ & $A^*$ & $^9\!G^o_1$ & $3.22\,[-7]$ & $-1.07\,[-6]$ & $-1.52\,[-6]$ & $2.94\,[-7]$ & $1.78\,[-8]$ & $3.08\,[-10]$ & $3.45\,[-12]$ & $3.46\,[-14]$ \\
    $B$ & $^9\!F_2$ & $B^*$ & $^9\!G^o_2$ & $1.81\,[-6]$ & $-8.17\,[-6]$ & $-1.12\,[-5]$ & $1.55\,[-6]$ & $9.99\,[-8]$ & $1.73\,[-9]$ & $1.93\,[-11]$ & $1.94\,[-13]$ \\
    $C$ & $^9\!F_3$ & $C^*$ & $^9\!G^o_3$ & $2.00\,[-6]$ & $-8.37\,[-6]$ & $-1.16\,[-5]$ & $1.73\,[-6]$ & $1.10\,[-7]$ & $1.90\,[-9]$ & $2.12\,[-11]$ & $2.13\,[-13]$ \\
    $D$ & $^7\!G_1$ & $D^*$ & $^7\!G^o_1$ & $1.19\,[-6]$ & $-1.34\,[-6]$ & $-2.33\,[-6]$ & $1.19\,[-6]$ & $6.52\,[-8]$ & $1.13\,[-9]$ & $1.26\,[-11]$ & $1.26\,[-13]$
\end{tabular}
\end{ruledtabular}
\end{table*}

\section{Long-Range BSM Parity Violation}
\label{sec:yukawa}

Beyond the Standard Model, new parity-violating interactions mediated by light bosons give rise to atomic-scale potentials with ranges much longer than the Fermi contact scale of the weak interaction~\cite{Dzuba:2017puc, Dzuba:2022vrv, Flambaum:2026dhv}.
A key consequence is that, unlike the nuclear-spin-independent weak interaction which predominantly involves $s_{1/2}$ and $p_{1/2}$ electrons near the nucleus, the longer-range BSM operator has non-negligible matrix elements for electrons in non-$s$ orbitals.
In Sm, with the leading $4f^66s5d$ and $4f^66s6p$ configurations, this opens additional contributions to the BSM APV amplitude not present at leading order in the Standard Model case, leading to potentially enhanced sensitivity to new physics.

Such interactions are described by a Yukawa-type parity-violating Hamiltonian~\cite{Dzuba:2017puc, Dzuba:2022vrv},
\begin{equation}
    {H}_{Y} = g_{\rm YPV}\Phi_Y(r)\,\gamma^5,
\end{equation}
where $g_{\rm YPV}$ is the new physics coupling constant and $\Phi_Y(r)$ is the Yukawa potential sourced by the nucleus,
\begin{equation}
    \Phi_Y(r) = \int \frac{e^{-\mu|\mathbf{r}-\mathbf{r}'|}}{4\pi|\mathbf{r}-\mathbf{r}'|}\,\rho_N(r')\,d^3r'.
\end{equation}
Here, $\mu = M_{\rm Y}c/\hbar$ is the inverse range parameter corresponding to mediator mass $M_Y$.
The coupling $g_{\rm YPV}$ has dimensions [$E\cdot L$], and is related to the dimensionless electron axial-vector and nucleon vector couplings, $g_e^A$ and $g_N^V$, of Ref.~\cite{Dzuba:2017puc} by
\begin{equation}
    g_{\rm YPV}
    = \hbar c\,A\,g_e^A g_N^V
    = \frac{A\,g_e^A g_N^V}{\alpha}\,E_h a_0,
    \label{eq:gYPV-units}
\end{equation}
where $A=Z+N$, and
\[
    g_N^V \equiv \frac{N g_n^V + Z g_p^V}{A}.
\]

\begin{figure}
\centering
    \includegraphics[width=\linewidth]{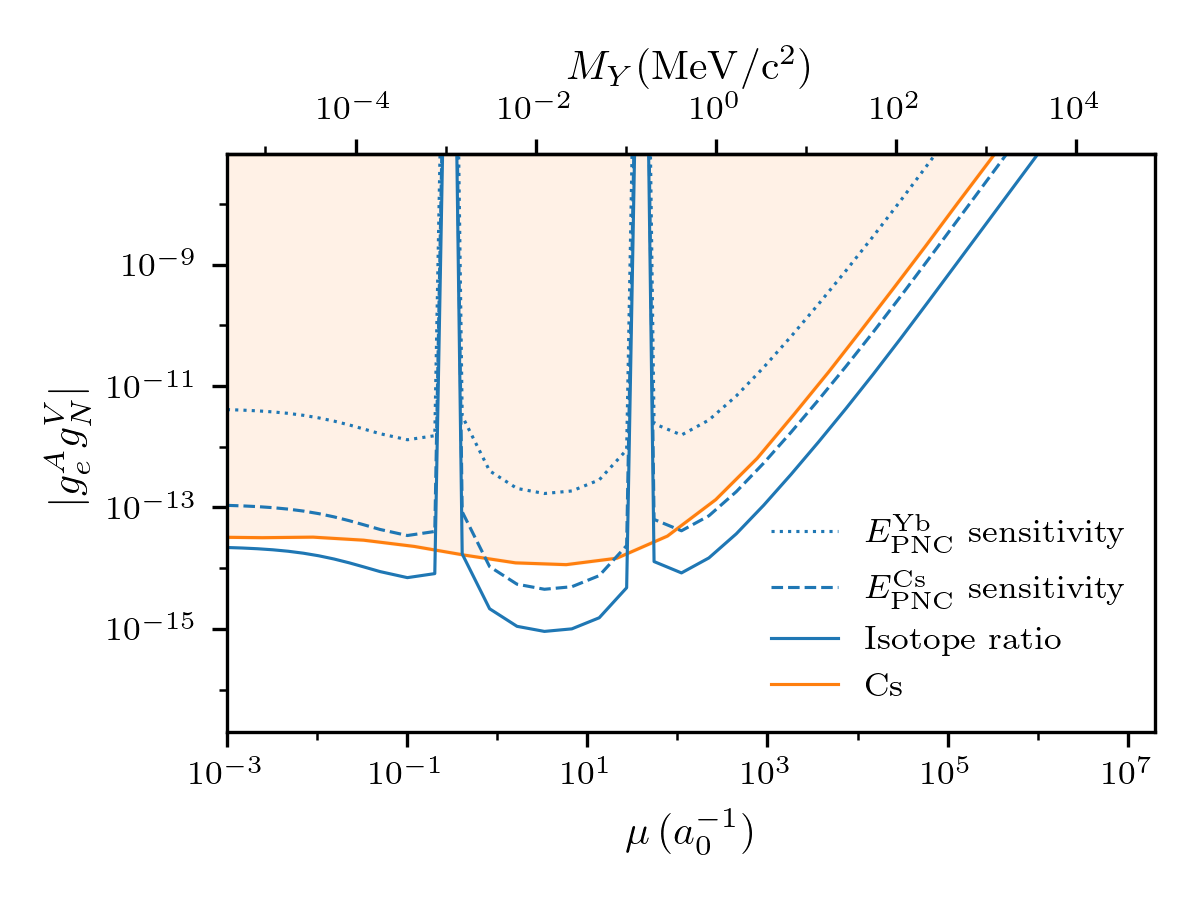}
    \caption{Projected sensitivity to $g^A_eg^V_N$ from the $g2\to C$ transition in Sm, assuming experimental precision similar to that of Yb~\cite{Tsigutkin:2009zz} (dotted) or Cs~\cite{Wood:1997zq} (dashed, with assumed $1\%$ theory uncertainty).
    The solid line assumes an isotope-ratio measurement with Cs-level precision. The shaded region is excluded by existing Cs measurements~\cite{Dzuba:2017puc}.}
    \label{fig:yukawa}
\end{figure}

In the pointlike nuclear limit, $H_Y$ reduces to
\[
    {H}_{Y,0} = g_{\rm YPV}\frac{e^{-\mu r}}{4\pi r}\,\gamma^5,
\]
while in the contact limit ($\mu\to\infty$) it approaches the weak-interaction form
\[
    {H}_{\infty} = \frac{g_{\rm YPV}}{\mu^2}\rho_N(r)\,\gamma^5.
\]
As $\mu \to \infty$ the Yukawa matrix elements reduce to the Standard-Model ones of Sec.~\ref{sec:amplitudes} under $g_{\rm YPV}/\mu^2 \to G_F Q_W/2\sqrt{2}$.
The resulting matrix elements of $H_Y$ between the near-degenerate pairs $A$--$D$, computed across a range of mediator masses, are given in Table~\ref{tab:Yukawa}.
The corresponding APV amplitudes follow from Eq.~\eqref{eq:Epv} with $H^Q_W\to H_Y$, using the $E1$ matrix elements of Table~\ref{tab:E1}.

The magnitudes are largest for $\mu\sim1$--$10\,a_0^{-1}$, where the range of the interaction is atomic.
At these ranges the interaction is not a contact interaction, so the matrix element is no longer purely determined by the $s_{1/2}$--$p_{1/2}$ mixing that dominates the Standard-Model $H^Q_W$ case.
Orbitals of higher angular momentum, whose contribution to $H^Q_W$ is suppressed by their small amplitude at the nucleus, sample the full range of the potential and contribute without this suppression.
For $\mu\gtrsim10^4\,a_0^{-1}$ the range is below the nuclear radius, and the matrix elements approach the contact limit, scaling as $\mu^{-2}$.
The matrix elements change sign twice, near $\mu\approx0.3$ and $40\,a_0^{-1}$, as the dominant contribution shifts between $s$--$p$ mixing near the nucleus and $d$--$p$ mixing at larger distances.
Near these zeros there is cancellation and thus larger uncertainty.

The projected sensitivity for a range of experimental situations is shown in Fig.~\ref{fig:yukawa}.
In particular, the ratio of APV amplitudes for two isotopes is free of atomic theory uncertainty, though is only sensitive to the isotope dependence of the ratio $H_Y/H^Q_W$ ($\propto A/Q_W$), which varies by about $5\%$ between $^{144}$Sm and $^{154}$Sm.
The existing Cs bounds imply that $H_Y$ could contribute at most ${\sim}3\%$ of the Standard-Model APV amplitude in Sm.

While the projected constraints are not substantially stronger than existing ones, the availability of several accessible transitions would be valuable in the event of a positive signal.
The ratio $\redmatel{X}{H_Y}{X^*}/\redmatel{X}{H^Q_W}{X^*}$ differs between pairs, e.g., by a factor of ${\sim}3$ between $C$ and $D$ for $\mu\sim1$--$10\,a_0^{-1}$ (Table~\ref{tab:Yukawa}), so isotope-ratio measurements on different pairs, which are free of atomic theory uncertainty, would allow a new-physics signal to be confirmed and its range $\mu$ to be constrained.

\section{Sensitivity to Variation of the Fine-Structure Constant}
\label{sec:alpha}

The pairs of close-lying energy levels that enhance the APV amplitudes also make Sm a sensitive probe of a possible space-time variation of the fine-structure constant $\alpha$~\cite{Dzuba:1999zz, Safronova:2017xyt}.
The dependence of an atomic frequency on $\alpha$ is conventionally parameterised as~\cite{Dzuba:1999zz}
\begin{equation}\label{eq:q}
  \omega = \omega_0 + q\,x,
\end{equation}
where $\omega_0$ and $\alpha_0$ denote the present-day values, 
\[
    x \equiv \left(\frac{\alpha}{\alpha_0}\right)^{2} - 1 
    ,
\]
and the coefficient $q$ (which has energy units) quantifies the relativistic sensitivity of each energy level to variations in $\alpha$ (relative to the ground state).
We obtain $q$ for each level by repeating the CIPT calculation explicitly varying the value of $\alpha$ around its physical value.

The relative sensitivity of a transition is characterised by the dimensionless enhancement factor
\begin{equation}\label{eq:K}
  \frac{\delta\omega}{\omega} = K\,\frac{\delta\alpha}{\alpha},
\end{equation}
where
$
    K = {2\,\Delta q}/{\omega},
$
with $\Delta q$ being the difference of the coefficients of the two levels and $\omega$ their separation.
The resulting values, listed in Table~\ref{tab:alpha}, reach $|K| \simeq 1.8\times10^{3}$, several orders of magnitude larger than for typical optical clock transitions, for which $|K|\lesssim10$~\cite{Safronova:2017xyt, Flambaum:2008kr}.
Also, this system possesses several $K$ values of different sign, leading both to enhanced sensitivity, and can be used to control/eliminate systematics.

\begin{table}
\begin{ruledtabular}
\caption{Sensitivity of transitions between close levels of opposite parity to variation of the fine-structure constant.
Also given are the transition frequency $\omega$, the difference $\Delta q$, and the enhancement factor $K = 2\Delta q/\omega$ of Eq.~\eqref{eq:K}.
Energies are in cm$^{-1}$; $K$ is dimensionless.
}
\label{tab:alpha}
    \begin{tabular}{ll D{.}{.}{5.2} D{.}{.}{4.0} D{.}{.}{2.2} D{.}{.}{5.0} D{.}{.}{4.0}}
     & \multicolumn{1}{c}{State} & \multicolumn{1}{c}{$E$~\cite{NIST}} & \multicolumn{1}{c}{$q$}
     & \multicolumn{1}{c}{$\omega$} & \multicolumn{1}{c}{$\Delta q$} & \multicolumn{1}{c}{$K$} \\
    \hline
    \smallspace
    $A^*$ & $^9\!G^o_1$ & 13999.50 & 1192 &       &       &      \\
    $A$   & $^9\!F_1$   & 14026.45 & 5163 & 26.95 & 3971  & 295  \\
    \smallspace
    $B$   & $^9\!F_2$   & 14365.50 & 5820 &       &       &      \\
    $B^*$ & $^9\!G^o_2$ & 14380.50 & 1620 & 15.00 & -4200 & -560 \\
    \smallspace
    $C^*$ & $^9\!G^o_3$ & 14915.83 & 2196 &       &       &      \\
    $C$   & $^9\!F_3$   & 14920.45 & 6263 &  4.62 & 4067  & 1761 \\
    \smallspace
    $D$   & $^7\!G_1$   & 15639.80 & 5382 &       &       &      \\
    $D^*$ & $^7\!G^o_1$ & 15650.55 & 1970 & 10.75 & -3412 & -635 \\
    \smallspace
          & $^9\!G_1$   & 13732.53 & 5146 &       &       &      \\
          & $^9\!G^o_0$ & 13796.36 &  955 & 63.83 & -4191 & -131
    \end{tabular}
\end{ruledtabular}
\end{table}

This mechanism is the same as that exploited in dysprosium, where a pair of opposite-parity levels with an even smaller splitting has been used to set laboratory limits on the temporal variation of $\alpha$~\cite{Dzuba:2003zz, Leefer:2013waa}.
The enhancement factors in Sm are smaller than in Dy, but several such transitions are available in the same atom, spanning a range of frequencies and both signs of $K$, and the relevant levels are the same ones already of interest for APV.
There is no strong cancellation in $\Delta q$ for any of the pairs, so we expect the tabulated $K$ to have reasonably high accuracy.

\section{Conclusion}

We have presented relativistic many-body calculations of the spectrum, electric and magnetic dipole transition amplitudes, and parity-violating matrix elements for Sm, identifying the near-degenerate opposite-parity level pairs most promising for enhanced APV measurements.
The largest amplitude, from the metastable $^7\!F_2$ level, is of the same order as the largest measured to date (in Yb), and a Stark-interference measurement appears feasible.
It would also constrain new physics: isotope ratios probe new contributions to the weak charge, with the neutron skin expected to be controllable as in Sn, while long-range parity-violating interactions mediated by keV-scale bosons receive additional contributions from electrons beyond $s_{1/2}$ and $p_{1/2}$.
The same pairs give transitions with enhancement factors for variation of $\alpha$ of up to $|K|\simeq2\times10^3$.
These results provide the theoretical foundation for ongoing and planned experiments.

\acknowledgments 
\noindent
This work was supported by the Australian Research Council (ARC) through Discovery Projects DP230101685 and DP230101058.
BMR acknowledges funding from the Gordon Godfrey Fellowship, and is grateful to the School of Physics, UNSW, Sydney for hospitality.
This work was supported by computational resources provided by The University of Queensland via the Friday supercomputer.

\bibliography{references,nist}

\end{document}